\ifdefined\pdfminorversion
\fi
\documentclass[final,5p,times,twocolumn]{elsarticle}
\usepackage{amsfonts,amsmath,amssymb,bm}
\usepackage[english]{babel}
\usepackage{graphicx}
\usepackage{indentfirst}
\usepackage{xcolor}
\usepackage{microtype}
\usepackage{hyperref}
\biboptions{sort&compress}
\definecolor{paperlink}{HTML}{194862}
\hypersetup{
colorlinks=true,
bookmarksopen=true,
unicode=true
}
\journal{Chinese Journal of Physics}

\begin{document}
\fontsize{10.5bp}{12.6bp}\selectfont
\setlength{\parindent}{21bp}
\hypersetup{citecolor=paperlink,urlcolor=paperlink,linkcolor=paperlink}

\begin{frontmatter}

\title{Single-loop nonadiabatic holonomic quantum gates\texorpdfstring{\\}{ }in a three-level dressed state space}

\author[1]{Fangzhou Jin\corref{cor1}}
\author[2]{Hong Sun}
\author[3]{Hui Zhou \corref{cor2}}

\address[1]{Department of Fundamental Subjects, Wuchang Shouyi University, Wuhan 430064, China}
\address[2]{School of Information Science andEngineering, Wuchang Shouyi University, Wuhan 430064, China}
\address[3]{School of Physics, Hefei University of Technology, Hefei 230009, China}

\cortext[cor1]{fzjin@wsyu.edu.cn}
\cortext[cor2]{zhouhui9240@163.com}

\begin{abstract}

We investigate the implementation of single-loop nonadiabatic holonomic quantum gates (NHQGs) within a three-level dressed-state space, which inherently resists decoherence. Through numerical simulations, we demonstrate that these single-loop NHQGs exhibit superior resilience to decoherence errors compared to those constructed in the original three-level space. This work enhances the practical feasibility of fault-tolerant geometric quantum computation.

\end{abstract}

\begin{keyword}
nonadiabatic holonomic quantum computation \sep dressed-state \sep geometric phase
\end{keyword}

\end{frontmatter}

\linespread{1.215}\fontsize{10.5bp}{12.6bp}\selectfont

\section{Introduction}
\label{section1}

Quantum computing is a promising frontier in modern computing, with the potential to solve problems that are intractable for classical computers \cite{nielsen2010quantum,ladd2010quantum}. However, quantum systems are highly vulnerable to errors, such as the control field inaccuracies and decoherence, which can significantly affect the reliability and performance of quantum algorithms. To address these challenges, nonadiabatic holonomic quantum computation (NHQC) \cite{Sjoqvist2012,Xu2012Nonadiabatic,zhang2023geometric,liang2023nonadiabatic} has been developed as a fault-tolerant approach that uses geometric phases to implement quantum gates that are less sensitive to control field errors. NHQC offers advantages over traditional quantum gates by eliminating the need for precise path control, making it more resilient to certain types of errors. Experimental validations of NHQC have been demonstrated in superconducting systems \cite{abdumalikov2013,xu2018singleloop,yan2019experimental,Xu2020Experimental}, nuclear magnetic resonance systems \cite{Feng2013Experimental,li2017experimental,Zhu2019Single}, and nitrogen-vacancy (NV) centers in diamond \cite{zu2014experimental,arroyo2014room,Zhou2017Holonomic}.

Despite its advantages, decoherence remains a major obstacle in practical quantum computing. This phenomenon, resulting from interactions between quantum systems and their environment, degrades quantum operation fidelity and hinders the success of quantum algorithms. While traditional NHQC schemes are robust against control errors, they do not effectively mitigate decoherence.
To address both control and decoherence errors, several NHQC approaches \cite{Xu2012Nonadiabatic,xu2014universal,Liang2014Nonadiabatic, Xue2015Universal,Zhao2016Nonadiabatic,song2016shortcuts, wang2018single,Zhang2014Quantum,Xu2014Protecting,Zhao2021Dynamical,wu2022unidirectional,Liu2023Decoherence} have been proposed, but they require additional auxiliary qubits, increasing resource demands and reducing system efficiency. Moreover, efforts have focused on improving control speed and robustness against systematic Rabi errors in NHQC \cite{Xu2015Nonadiabatic,sjoqvist2016nonadiabatic,Herterich2016Single, Xue2017Nonadiabatic, Xu2017Composite,Hong2018Implementing,Liu2019Plug,Xing2020Nonadiabatic,Wu2020Holonomic,Sun2021OneStep,Zhao2023Nonadiabatic,kang2023effective,Shen2023Accelerated,Jin2024Geometric,Cooke2024Investigation, 2024Estimate,Chen2024Universal,Song2024Fast,Tanhayi2024Proposal,Fang2024Nonadiabatic,Liang2024Nonadiabatic,Liang2024Nonadiabatic2}.

 Recent research \cite{Jin2025Nonadiabatic} has proposed utilizing a three-level dressed-state space to implement NHQGs,  removing the necessity for auxiliary qubits and providing intrinsic protection against decoherence. Dressed states, resulting from the interaction between quantum systems and external fields, offer a robust structure that enhances coherence protection, thereby improving the performance of quantum tasks \cite{Wilson2007Coherence,timoney2011quantum, cai2012robust,Xu2012Coherence,belthangady2013dressed,koshino2013implementation,Golter2014Protecting,teissier2017hybrid,Xue2017Nonadiabatic,barfuss2018phase,Kolbl2019Initialization,Jin2025Nonadiabatic}. NHQGs in the dressed-state space significantly improve the resilience of quantum gates to both control field errors and decoherence, offering a more efficient and scalable approach to quantum computation.

Earlier NHQC schemes required two separate continuous evolution operators to implement arbitrary single-qubit gates, which increased complexity. To address this, methods for achieving arbitrary single-qubit gates through single-loop evolution have been developed \cite{Xu2015Nonadiabatic,sjoqvist2016nonadiabatic,Herterich2016Single,li2017experimental,wang2018single,xu2018singleloop,Zhu2019Single}, simplifying gate implementation and reducing operational time.
In this letter, we present a scheme to realize single-loop NHQGs within the dressed-state space. Through numerical simulations, we demonstrate that these gates exhibit superior resistance to decoherence compared to traditional NHQGs in a standard three-level space. This work presents a potential approach for quantum computing that may reduce the need for auxiliary qubits, and improve the robustness of quantum gates, offering possibilities for more efficient and fault-tolerant quantum computing systems.

\section{Single-loop NHQGs}
\label{section2}
\begin{figure}
\centering
\includegraphics[width=1\columnwidth]{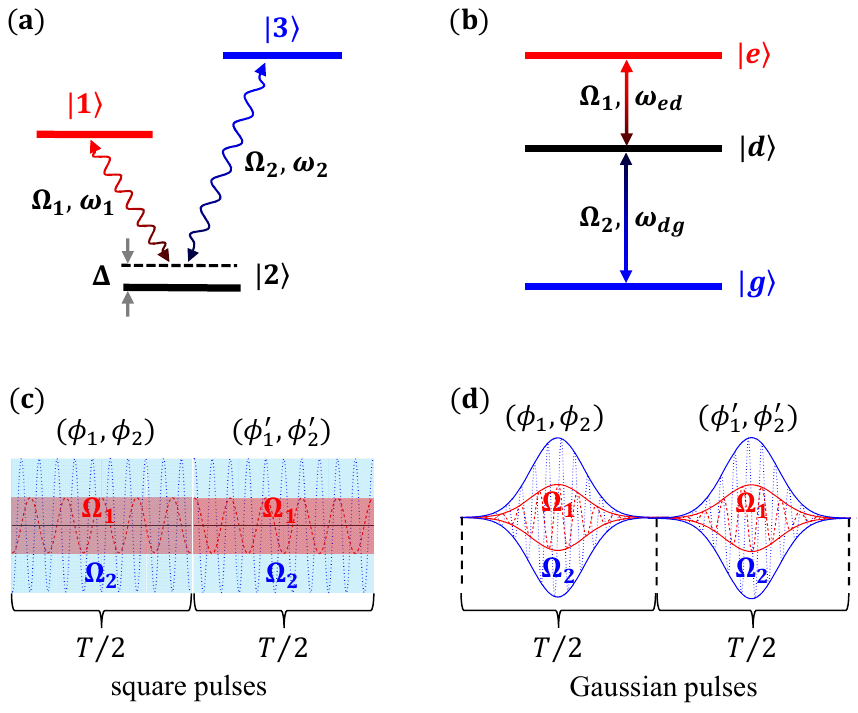}
\caption{(color online). (a) A three-level system consisting of orthonormal basis states $|1\rangle$, $|2\rangle$ and $|3\rangle$, where transitions are permitted between  $|1\rangle\leftrightarrow|2\rangle$ and $|2\rangle\leftrightarrow|3\rangle$. (b) The system in (a) forms dressed states \{$|e\rangle$,~$|d\rangle$,~$|g\rangle$\}, with $\omega_{ed}$, $\omega_{dg}$ and $\omega_{eg}$ representing the energy gaps. Transitions between these dressed states are induced by modulating the amplitude and phase of the driving fields. (c)  Schematic of square pulses for implementing single-loop NHQGs. (d) Schematic of Gaussian pulses for implementing single-loop NHQGs.
}
\label{figure1}
\end{figure}

The single-loop NHQGs protocol \cite{Xu2015Nonadiabatic,Herterich2016Single,liang2023nonadiabatic} is considered for a three-level system with energy eigenvalues $E_1,~E_2$ and $E_3$,  corresponding to the energy eigenstates \{$|1\rangle$,~$|2\rangle$,~$|3\rangle$\}, respectively, as illustrated in Fig.~\ref{figure1}(a).  The allowed transitions are $|1\rangle\leftrightarrow|2\rangle$ and $|2\rangle\leftrightarrow|3\rangle$,  and these states form a V-type configuration, where external control fields with frequencies $\omega_1=(E_1-E_2)/\hbar-\Delta$ and $\omega_2=(E_3-E_2)/\hbar-\Delta$ drive transitions from $|1\rangle$ and $|3\rangle$ to the ancillary level $|2\rangle$. For simplicity, we set $\hbar=1$ throughout the rest of this paper. The Rabi frequencies of the driving fields are time-dependent and denoted as $\Omega_1 (t)$ and $\Omega_2 (t)$, with phases $\phi_1$ and $\phi_2$, respectively. The detuning  $\Delta$ is set to be zero. In the rotating frame and under the rotating wave approximation, the Hamiltonian for this system is:
\begin{equation} \label{Hamiltonian0}
\begin{split}
H_0(t)=& \frac{ \Omega_1 (t)}{2}e^{-i \phi_1}|1\rangle \langle 2|+ \frac{ \Omega_2 (t)}{2}e^{-i \phi_2} |3\rangle \langle 2|+ \text{H.c.}\\
=& \frac{ \Omega (t)}{2}e^{-i \phi_1}|b_0\rangle \langle 2|+ \text{H.c.},
\end{split}
\end{equation}
where $|b_0\rangle=\sin(\theta/2)|1\rangle-\cos(\theta/2)e^{i \phi}|3\rangle$ is the bright state, with $\phi=\phi_1-\phi_2+\pi$.  Additionally, $\Omega (t)=\sqrt{\Omega_1^2 (t)+\Omega_2^2 (t)}$, and $\tan(\theta/2)=\Omega_1 (t)/\Omega_2(t)$. The dark state of this three-level system is $|d_0\rangle=\cos(\theta/2)e^{-i \phi}|1\rangle+\sin(\theta/2)|3\rangle$. In the \{$|b_0\rangle,|d_0\rangle,|2\rangle$\} basis, the Hamiltonian $H_0(t)$ describes a resonant coupling between the bright state $|b_0\rangle$ and the ancillary state $|2\rangle$, while the dark state $|d_0\rangle$ remains decoupled.

To implement a universal set of single-qubit holonomic gates using a single-loop protocol, we divide the evolution period into two equal intervals. The phases are set as $\phi_1=0$ and $\phi_2=\pi-\phi$ for the first interval $t\in[0,T/2]$,  and $\phi_1'=\pi-\gamma$ and $\phi_2'=2\pi-\phi-\gamma$ for the second interval $t\in[T/2,T]$. We also enforce the conditions $\int_{0}^{T/2}\frac{\Omega (t)}{2} dt=\pi/2$ and $\int_{T/2}^{T}\frac{\Omega (t)}{2} dt=\pi/2$. The Hamiltonians for these two intervals are $H_1(t)=-\frac{\Omega (t)}{2}(|b_0\rangle \langle 2|+|2\rangle \langle b_0|)$ and $H_2(t)=-\frac{\Omega (t)}{2}(e^{i \gamma}|b_0\rangle \langle 2|+e^{-i \gamma}|2\rangle \langle b_0|)$. Thus, in the qubit subspace \{$|1\rangle,|3\rangle$\}, the evolution operator forms the holonomic single-qubit gate:
\begin{equation} \label{operatorU}
\begin{split}
&U_0(\theta,\gamma,\phi) \\
&\quad=\begin{pmatrix}
 \cos\frac{\gamma}{2}- i \sin\frac{\gamma}{2} \cos \theta  & -i \sin\frac{\gamma}{2} \sin \theta~ e^{i \phi}  \\
-i \sin\frac{\gamma}{2} \sin \theta~ e^{-i \phi}  & \cos\frac{\gamma}{2}+ i \sin\frac{\gamma}{2} \cos \theta
\end{pmatrix}\\
&\quad=\exp(-i\frac{\gamma}{2}\vec{n} \cdot \vec{\sigma}),
\end{split}
\end{equation}
where $\vec{n}=(\sin \theta \cos \phi,\sin \theta \sin \phi,\cos \theta)$ represents the rotation axis, $\gamma$ is the rotation angle, and $\vec{\sigma}$ is the Pauli vector operators for the logical qubit. By varying the parameters $\theta$, $\phi$, and $\gamma$,
arbitrary single-qubit gates can be constructed. The evolution corresponds to a single-loop trajectory on the Bloch sphere.  For example, $X_{\pi}=U_0(\pi/2,\pi,0)$  represents a $\pi$-rotation around the $x$-axis, $H=U_0(\pi/4,\pi,0)$ represents the Hadamard gate, and $Z_{\pi}=U_0(0,\pi,0)$ corresponds to a $\pi$-rotation around the $z$-axis.

\section{Single-loop NHQGs in the dressed state space}
\label{section3}
We now construct single-loop NHQGs in a three-level dressed state space. As shown in Fig.~\ref{figure1}(a), the detuning  $\Delta$ remains nonzero, and the Rabi frequencies  $\Omega_1$ and $\Omega_2$ of the two driving fields are fixed at $\Omega_0$. The Hamiltonian in the rotating frame, under the rotating wave approximation, is:
\begin{equation} \label{Hamiltonian3}
H_3=\Delta |1\rangle \langle 1|+\Delta |3\rangle \langle 3|+\frac{\Omega_0}{2} S_x,
\end{equation}
where $S_x$ is the Pauli-$x$ matrix for a spin-1 system. The eigenstates of $H_3$ are the dark state $|d\rangle$ and the dressed states $|e\rangle$ and $|g\rangle$,  expressed as:
\begin{equation}\label{eigenstates}
\begin{array}{l}
  |d\rangle=(|1\rangle- |3\rangle)/\sqrt{2},
  \\[6pt]
  |e\rangle=\sin{\alpha}~|2\rangle+ \cos{\alpha}~|b\rangle,
  \\[6pt]
  |g\rangle=-\cos{\alpha}~|2\rangle+ \sin{\alpha}~|b\rangle,
\end{array}
\end{equation}
where $|b\rangle=(|1\rangle+ |3\rangle)/\sqrt{2}$ is the bright state,
and $\tan{(2 \alpha)=\sqrt{2}~ \Omega_0/\Delta}$. The eigenvalues are $\omega_d=\Delta$ and $\omega_{e,g}=(\Delta \pm \sqrt{\Delta^2+2 \Omega_0^2})/2$.  Together, these states form a new three-level system.  By applying external control fields $\Omega_{r1} (t)$ and $\Omega_{r2} (t)$ for the transitions $|e\rangle\leftrightarrow|d\rangle$ and $|d\rangle\leftrightarrow|g\rangle$ in this three-level system \cite{Jin2025Nonadiabatic}, as shown in Fig.~\ref{figure1}(b), single-loop NHQGs can be realized. 
As reported in Reference \cite{Jin2025Nonadiabatic}, quantum states in the dressed-state basis exhibit insensitivity to environmental noise. This is because the first-order terms of the energy level differences induced by weak environmental magnetic fields vanish, and the coefficient of the second-order terms can be minimized by appropriately selecting the detuning $\Delta$ and Rabi frequency $\Omega_0$, thereby reducing the impact of environmental noise. Consequently, the quantum states spanned by the dressed-state basis \{$|d\rangle$, $|e\rangle$, $|g\rangle$\} are robust against environmental noise, endowing the single-loop NHQGs with decoherence resistance. The detailed mechanism is discussed below.

We begin by considering the original Hamiltonian in the laboratory frame, given by:
\begin{equation} \label{Hamiltonian4}
\begin{split}
H_4(t)=&E_1 |1\rangle \langle 1|+E_2 |2\rangle \langle 2|+E_3 |3\rangle \langle 3|\\
&+ \sqrt{2}\Omega_0[\cos(\omega_1t+\varphi_1(t)) \\
&\quad+\cos(\omega_2t+\varphi_2(t))]S_x \\
&+ 2\sqrt{2}\Omega_y(t)[\cos(\omega_1 t+\varphi_1(t)+\frac{\pi}{2})\\
&\quad+\cos(\omega_2 t+\varphi_2(t)-\frac{\pi}{2})]S_x.
\end{split}
\end{equation}
Here, $\omega_1=E_1-E_2-\Delta$ and $\omega_2=E_3-E_2-\Delta$ are the frequencies of the two driving fields, and $\varphi_1(t)$ and $\varphi_2(t)$ represent the time-dependent phase variations. We then transform this Hamiltonian into the rotating frame via  the unitary operator $U_r$, applying the rotating wave approximation to obtain the Hamiltonian in the rotating frame:
\begin{equation} \label{Hamiltonian5}
\begin{split}
H_{5}(t)=&U_r H_{4}(t) U_r^\dagger-i U_r \frac{dU_r^\dagger}{dt}\\
=&\Delta |1\rangle \langle 1|+ \Delta |3\rangle \langle 3| +\frac{\Omega_0}{2} S_x \\
&-\dot{\varphi}_1(t)|1\rangle \langle 1| -\dot{\varphi}_2(t)|3\rangle \langle 3|+\Omega_y(t) S_y,
\end{split}
\end{equation}
The unitary operator is expressed as $U_r=e^{\frac{i [\omega_1 t+\varphi_1(t)]}{2} (S_z^2+S_z)+\frac{i [\omega_2 t+\varphi_2(t)]}{2} (S_z^2-S_z)}$, and $S_z$ represents the Pauli-$z$ matrix for spin-1 system. The time-dependent phase variations are assumed to follow the form:
\begin{equation}\label{phaseterms}
\begin{array}{l}
  \varphi_1(t)=-\frac{a_{r}\sin(\omega_{ed}t)}{\omega_{ed} \cos\alpha}-\frac{ b_{r}\sin(\omega_{dg}t)}{\omega_{dg} \sin\alpha},
  \\[6pt]
  \varphi_2(t)=\frac{a_{r}\sin(\omega_{ed}t)}{\omega_{ed} \cos\alpha}+\frac{ b_{r}\sin(\omega_{dg}t)}{\omega_{dg} \sin\alpha}.
\end{array}
\end{equation}
Here, $\alpha=\arctan(\sqrt{2}~ \Omega_0/\Delta)/2$, $\omega_{ed}=\omega_{e}-\omega_{d}$ and $\omega_{dg}=\omega_{d}-\omega_{g}$ represent the frequency differences between the respective levels. The Hamiltonian $H_{5}(t)$ simplifies to:
\begin{equation} \label{Hamiltonian5p}
H_5(t)=H_3+ \Omega_{y}(t) S_y+\Omega_{z}(t) S_z .
\end{equation}
Here, $\Omega_{y}(t)$ and $\Omega_{z}(t)$ represent the time-dependent Rabi frequencies along the $y$-axis and $z$-axis, respectively, and are defined as:
\begin{equation} \label{Omegayz}
\begin{split}
&\Omega_{y}(t)=a_i~ \csc \alpha ~ \cos( \omega_{ed} t) +b_i~\sec  \alpha ~ \cos( \omega_{dg} t), \\
&\Omega_{z}(t)=a_r~ \sec \alpha ~ \cos( \omega_{ed} t) +b_r~\csc  \alpha ~ \cos( \omega_{dg} t).
\end{split}
\end{equation}
The parameters $a_i,~b_i,~a_r,~b_r$ are real numbers. In Equation (\ref{Hamiltonian5p}), the first term $H_3$ is responsible for constructing the dressed-state space, while the remaining two terms represent the driving field within this subspace. After applying the rotating wave approximation and transforming  $H_5(t)$ to the dressed-state basis, the Hamiltonian for the dressed-state space simplifies to \cite{Jin2025Nonadiabatic}:
\begin{equation} \label{Hamiltonian6}
H_6(t)=\frac{1}{2}(a_r+a_i i)|d\rangle \langle e|+ \frac{1}{2}(b_r+b_i i) |d\rangle \langle g|+ \text{H.c.}
\end{equation}
By setting $a_r=\Omega_{1}(t)\cos \phi_1$, $a_i=-\Omega_{1}(t)\sin \phi_1$, $b_r=\Omega_{2}(t)\cos \phi_2$ and $b_i=-\Omega_{2}(t)\sin \phi_2$,  we obtain:
\begin{equation} \label{Hamiltonian6p}
\begin{split}
H_6(t)=& \frac{ \Omega_{1} (t)}{2}e^{-i \phi_1}|e\rangle \langle d|+ \frac{ \Omega_{2} (t)}{2}e^{-i \phi_2} |g\rangle \langle d|+ \text{H.c.} \\
=&\frac{ \Omega (t)}{2}e^{-i \phi_1}|B\rangle \langle d|+ \text{H.c.},
\end{split}
\end{equation}
where $|B\rangle=\sin(\theta/2)|e\rangle-\cos(\theta/2)e^{i \phi}|g\rangle$ denotes the bright state in the dressed-state space, with $\phi=\phi_1-\phi_2+\pi$. The corresponding dark state of this space is $|D\rangle=\cos(\theta/2)e^{-i \phi}|e\rangle+\sin(\theta/2)|g\rangle$. In the \{$|B\rangle,|D\rangle,|d\rangle$\} basis, the Hamiltonian $H_6(t)$ induces resonant coupling between the bright state $|B\rangle$ and the ancillary state $|d\rangle$, whereas the dark state $|D\rangle$ remains decoupled. Under cyclic evolution, a quantum gate dependent on $\theta$ and $\phi$ is obtained. Notably, as no transitions occur between $|B\rangle$ and $|D\rangle$ when $\theta$ is time-independent, and no dynamical phases arise from the on-resonance drives, the resulting gates are holonomic \cite{Sjoqvist2012}. We then split the evolution time $T$ into two equal intervals, consistent with the settings in Section \ref{section2}; thus, within the qubit subspace \{$|e\rangle,|g\rangle$\}, the resulting holonomic single-qubit gate is given by:
\begin{equation} \label{operatorUp}
\widetilde{U_0}(\theta,\gamma,\phi)=\exp(-i\frac{\gamma}{2}\vec{n} \cdot \vec{\sigma}).
\end{equation}
This operation (\ref{operatorUp}) is consistent with that presented in Equation (\ref{operatorU}), enabling the implementation of arbitrary single-loop NHQGs for a single qubit in the computational basis 
 $\{|e\rangle,~|g\rangle\}$. Specifically, the parameter $\theta$ is given by $\tan(\theta/2)=\Omega_1 (t)/\Omega_2(t)$, and $\phi$ is defined as $\phi=\phi_1-\phi_2+\pi$, and $\gamma$ can be determined via the phase settings 
 $\phi_1'=\pi-\gamma$ and $\phi_2'=2\pi-\phi-\gamma$ for the second interval $t\in[T/2,T]$.

A nontrivial two-qubit nonadiabatic holonomic gate can be realized by employing a three-level $\Lambda$ system for the target qubit, which couples to the control qubit (defined by the basis vectors  $|\uparrow\rangle$ and $|\downarrow\rangle$) \cite{Sjoqvist2012,zu2014experimental,Jin2025Nonadiabatic}. By precisely applying state-selective control fields, the dressed-state space can be constructed within the three-level $\Lambda$ subsystem, and the holonomic gate $\widetilde{U_0}(\theta,\gamma,\phi)$ can be further implemented therein. For the entire system, the controlled holonomy operator $U_2(\tau)=|\uparrow\rangle\langle\uparrow|\otimes\widetilde{U_0}+|\downarrow\rangle\langle\downarrow|\otimes I$   is achieved in the computational basis  $\{|e,\uparrow\rangle,~|g,\uparrow\rangle,~|e,\downarrow\rangle,~|g,\downarrow\rangle\}$, with $I$ representing the $2\times 2$ identity matrix. These gates form a universal set of single-loop holonomic gates for geometric quantum computing, enabling the implementation of all geometric quantum algorithms. Notably, since $\widetilde{U_0}(\theta,\gamma,\phi)$ operates in the dressed-state subspace, the resulting controlled gate inherits the  robustness of the  $\Lambda$ system against environmental noise. For example, in NV center systems, such a gate can be realized by coupling the electron spin of a negatively ground state, serves as the $\Lambda$ system, while the nuclear spin $C^{13}$, characterized by significantly longer dephasing times, functions as the control qubit \cite{zu2014experimental}. As $\widetilde{U_0}(\theta,\gamma,\phi)$  is implemented on the electron spin within the noise-resilient dressed-state subspace, the overall performance of the controlled holonomic gate is significantly enhanced in terms of robustness to environmental noise.

\section{Robustness to decoherence}
\label{section4}

In the spin quantum system, decoherence originates from fluctuations in the surrounding nuclear spin bath, which effectively act as a weak, randomly fluctuating magnetic field $B$ along the $z$ direction. This noise can be described by the term $\gamma B S_z$, where $\gamma$ denotes the electron gyromagnetic ratio. For convenience, we use $\delta$ to denote $\gamma B$  (representing the noise strength), with a typical magnitude $\delta \sim 1/T_2^{\ast}$ \cite{Rabl2009Strong}, where $T_2^{\ast}$ is the dephasing time.
Quantum states in the dressed-state basis experience minimal disturbance from this noise, mitigating decoherence. Consequently, single-loop NAHGs realized in the dressed-state space exhibit inherent resistance to decoherence.

\begin{figure}[!t]
\centering
\includegraphics[width=1\columnwidth]{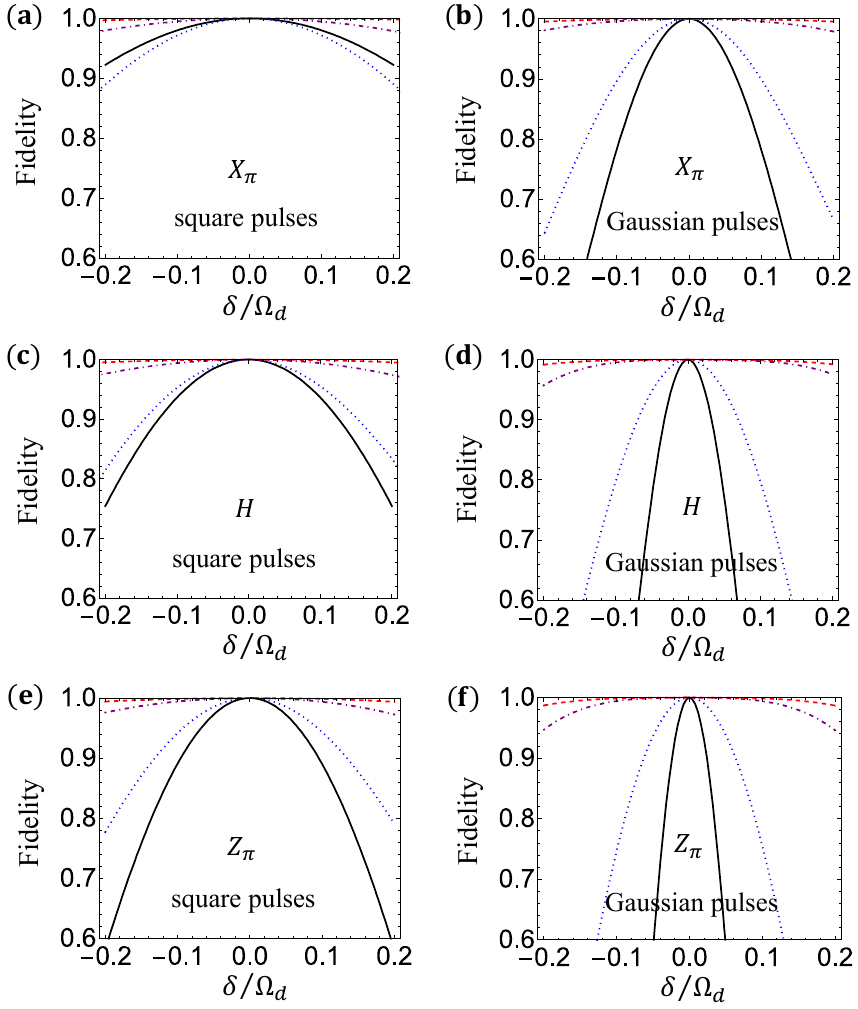}
\caption{(color online). Comparison of the fidelity between conventional single-loop NHQGs in a standard three-level quantum system (black solid line) and those implemented in the dressed-state space (dashed lines), as a function of the environmental noise ratio $\delta/ \Omega_d$. The red dashed line shows fidelity at $\Omega_0/\Delta=5$, demonstrating optimal performance. The purple dash-dot line represents $\Omega_0/\Delta=3$, showing moderate fidelity, while the blue dotted line corresponds to $\Omega_0/\Delta=1$, showing the lowest fidelity. The parameters used are:  $\Delta=10$ MHz , $\Omega_d=10$ MHz. (a) and (b) show the fidelity of gate $X_{\pi}=U_0(\pi/2,\pi,0)$ for square and Gaussian pulses, respectively. (c) and (d) show the fidelity of gate $H=U_0(\pi/4,\pi,0)$ for square and Gaussian pulses, respectively. (e) and (f) show the fidelity of gate $Z_{\pi}=U_0(0,\pi,0)$ for square and Gaussian pulses, respectively.
}
\label{figure2}
\end{figure}

We numerically simulate the fidelity between conventional single-loop NHQGs in a standard three-level quantum system and those implemented in the dressed-state space, as a function of the environmental noise ratio $\delta/ \Omega_d$.  Both square and Gaussian pulses are used. The square pulses are defined as $\Omega_1(t)=\tan\frac{\theta}{2} \Omega_d$ and $\Omega_2(t)= \Omega_d$, with $\Omega(t)=\sqrt{\Omega_1^2 (t)+\Omega_2^2 (t)}=\Omega_d/\cos\frac{\theta}{2}$. The evolution period $T$ is split into two equal intervals: for $t\in[0,T/2]$, the phases are set as $\phi_1=0$ and $\phi_2=\pi-\phi$; for $t\in[T/2,T]$, the phases are $\phi_1'=\pi-\gamma$ and $\phi_2'=2\pi-\phi-\gamma$. The total time $T$ satisfies $\int_{0}^{T/2}\frac{\Omega (t)}{2} dt=\pi/2$ and $\int_{T/2}^{T}\frac{\Omega (t)}{2} dt=\pi/2$. The Gaussian pulses are defined as $\widetilde{\Omega}_1(t)=\tan(\theta/2) \Omega_d~e^{-(t-t_f)^2/\tau^2}$ and $\widetilde{\Omega}_2(t)= \Omega_d~e^{-(t-t_f)^2/\tau^2}$, with $\widetilde{\Omega} (t)=\sqrt{\widetilde{\Omega}_1^2 (t)+\widetilde{\Omega}_2^2 (t)}=\Omega~e^{-(t-t_f)^2/\tau^2}$, and $t_f=2\pi/\Omega$. The value of parameter $\tau$  is chosen to satisfy $\int_{0}^{T/2}\frac{\widetilde{\Omega} (t)}{2} dt=\pi/2$ and $\int_{T/2}^{T}\frac{\widetilde{\Omega} (t)}{2} dt=\pi/2$, and the phase conditions are identical to those for square pulses. Schematic representations of the square and Gaussian pulse sequences used for implementing single-loop NHQGs are shown in Fig.~\ref{figure1}(a) and Fig.~\ref{figure1}(b), respectively.

The Hamiltonian for a three-level system subject to environmental noise errors is expressed as:
\begin{equation} \label{hamiltonian7}
\begin{split}
 H_7(t)=&\frac{ \Omega_1 (t)}{2}e^{-i \phi_1}|1\rangle \langle 2|+ \frac{ \Omega_2 (t)}{2}e^{-i \phi_2} |3\rangle \langle 2|+ \text{H.c.}\\
 &+\delta (|1\rangle \langle 1|-|3\rangle \langle 3|).
\end{split}
\end{equation}
For the dressed-state space, the Hamiltonian including errors in the rotating frame is given by \cite{Jin2025Nonadiabatic}:
\begin{equation} \label{hamiltonian8}
\begin{split}
 H_8(t)=&\frac{ \Omega_1 (t)}{2}e^{-i \phi_1}|e\rangle \langle d|+ \frac{ \Omega_2 (t)}{2}e^{-i \phi_2} |g\rangle \langle d|\\
 &+\delta (  e^{i\omega_{ed} t} \cos \alpha |e\rangle \langle d| \\
 &\quad+ e^{i\omega_{dg} t} \sin \alpha |g\rangle \langle d|)+\text{H.c.},
\end{split}
\end{equation}
where $\alpha=\arctan(\sqrt{2}~\Omega_0/\Delta)/2$. The parameters used are  $\Delta=10$ MHz , $\Omega_d=10$ MHz. The evolution operators $U_{7(8)}(t)$ for each basis state are computed numerically using the expression:
\begin{equation} \label{operator1}
U_{7(8)}(t)=\text{exp} [-i \int_{0}^{t}H_{7(8)}(t')dt'],
\end{equation}
which applies a method that decomposes the unitary evolution into products over small time intervals $\Delta t$, and takes the limit as $\Delta t \rightarrow 0$. This calculation provides the numerical holonomy operators $U_{7}'$ and $U_{8}'$ for the computational bases $\{|1\rangle,~|3\rangle\}$ and $\{|e\rangle,~|g\rangle\}$, respectively. The fidelity of the gate is then determined by:
\begin{equation} \label{fidelity1}
F=|Tr(U_{7(8)}'U_0^{\dagger}(\theta,\gamma,\phi))|/2,
\end{equation}
where $U_0^{\dagger}(\theta,\gamma,\phi)$ is the complex conjugate of the ideal gate. The gates considered include:  $U_0(\pi/2,\pi,0)$  corresponds to the $X_{\pi}$ gate, $U_0(\pi/4,\pi,0)$ represents the Hadamard gate, and $U_0(0,\pi,0)$  is the $Z_{\pi}$ gate.

Figure~\ref{figure2} demonstrates the improved resilience of single-loop NHQGs in the dressed-state space against environmental noise. The black solid lines represent the fidelities of conventional single-loop NHQGs in a standard three-level system. Since the performance of dressed-state NHQGs depends on the ratio  $\Omega_0/\Delta$ \cite{Jin2025Nonadiabatic}, so we evaluate the gate fidelity across different values of this ratio. The red dashed line corresponds to $\Omega_0/\Delta=5$, showing the highest fidelity and indicating optimal performance. The purple dash-dot line represents $\Omega_0/\Delta=3$, with intermediate fidelity, while the blue dotted line corresponds to $\Omega_0/\Delta=1$, showing the lowest fidelity among the cases considered. These results demonstrate that the gate's resilience to decoherence improves with increasing $\Omega_0/\Delta$. Notably, when $\Omega_0/\Delta >3$, single-loop NHQGs implemented in the dressed-state space exhibit superior robustness to environmental noise compared to those in a standard three-level system, for both square pulses [Figs.~\ref{figure2}(a), (c), (e)] and Gaussian pulses [Figs.~\ref{figure2}(b), (d), (f)].

\section{Conclusion}
\label{section5}
In this work, we proposed a novel realization of single-loop NHQGs within the dressed-state qubit space. By exploiting the unique properties of dressed states, our method effectively mitigates decoherence, improving the robustness and fidelity of quantum operations. Numerical simulations show that the single-loop NHQGs offer better resistance to decoherence compared to conventional nonadiabatic geometric quantum gates. These findings contribute to the development of fault-tolerant geometric quantum computation, suggesting that our approach may be a viable option for future quantum computing implementations. Additionally, the single-loop NHQGs can be implemented in various three-level quantum systems, including NV centers, superconducting circuits, cold atoms, trapped ions, and quantum dots.

\section*{CRediT authorship contribution statement}
Fangzhou Jin: Investigation, Theoretical calculation, Writing – original draft, Supervision; Hong Sun: Conceptualization, Visualization, Data curation; Hui Zhou: Supervision, Resources, Conceptualization.
\section*{Data availability}
No data was used for the research described in the article.
\section*{Declaration of competing interest} 
The authors declare that they have no known competing financial interests or personal relationships that could have appeared to influence the work reported in this paper.

\section*{Acknowledgements}
The work is supported by the funding provided by the Natural Science Foundation of Hubei Province (Grant No. JCZRMS202602207).  H. Zhou thanks the funding from the National Natural Science Foundation of China (Grants No.12104282) and the Fundamental Research Funds for the Central Universities (Grant No. JZ2024HGTB0253).

\begingroup
\raggedbottom
\linespread{1.0}\fontsize{10.1bp}{12bp}\selectfont
\renewcommand{\bibfont}{\raggedright\interlinepenalty=10000\relax}
\setlength{\bibsep}{2.5pt plus 0.5pt minus 0.5pt}

\endgroup

\end{document}